\documentclass[a4paper, 10pt, twocolumn]{article} 
\usepackage[british]{babel}
\usepackage{microtype}
\usepackage{amsmath,amsfonts,amsthm}
\usepackage[svgnames,table]{xcolor}
\definecolor{GammaDarkGreen}{rgb}{0.113,0.278,0.2745}
\definecolor{GammaCharcoal}{rgb}{0.0706, 0.0706, 0.0706}
\definecolor{GammaRed}{HTML}{B71325}
\definecolor{GammaGreen}{HTML}{004846}
\usepackage{booktabs}
\usepackage{lastpage}
\usepackage{graphicx}
\usepackage{enumitem}
\setlist{leftmargin=*,itemsep=0.4ex,parsep=0ex,topsep=0.8ex,partopsep=0ex}
\setlist[itemize]{label=\color{GammaRed}$\triangleright$}
\usepackage{sectsty}
\chapterfont{\normalfont\Large\color{GammaRed}}
\sectionfont{\normalfont\Large\color{GammaRed}}
\subsectionfont{\normalfont\large\color{GammaCharcoal}}
\subsubsectionfont{\normalfont\normalsize\color{GammaGreen}}

\usepackage{subfig}

\usepackage{caption}
\DeclareCaptionLabelFormat{abbrevfig}{\color{GammaRed}Fig.\ #2}
\DeclareCaptionLabelFormat{abbrevtab}{\color{GammaRed}Tab.\ #2}
\usepackage[pdftex]{hyperref}
\pdftrailerid{}
\hypersetup{colorlinks=true,linkcolor=GammaDarkGreen,citecolor=GammaDarkGreen,filecolor=GammaDarkGreen,urlcolor=GammaDarkGreen}

\addto\extrasenglish{%
}

\usepackage{geometry}
\usepackage[utf8]{inputenc}
\usepackage[T1]{fontenc}
\IfFileExists{nimbusmononarrow.sty}{\usepackage{nimbusmononarrow}}{}
\usepackage{tgheros}
\usepackage{sansmath}
\usepackage{fancyhdr}
\usepackage{titling}

\newcommand{\authorstyle}[1]{{\large\color{GammaCharcoal}#1}}
\newcommand{\institution}[1]{{\footnotesize\itshape\color{GammaDarkGreen}#1\/}}
\newcommand{\onbehalf}[1]{{\large\color{GammaCharcoal}#1}}

\pretitle{%
    \noindent
    \begin{minipage}[t]{0.63\textwidth}\vspace{20pt}
        \LARGE\color{GammaRed}
}

\posttitle{%
    \end{minipage}%
    \hfill
    \begin{minipage}[t]{0.33\textwidth}\vspace{-50pt}
        \raggedleft
        \includegraphics[width=\linewidth]{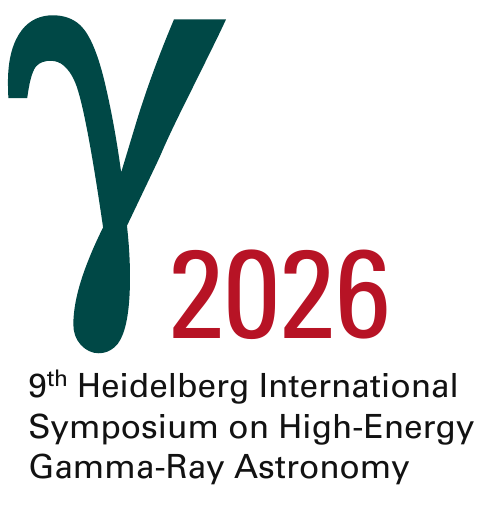}
    \end{minipage}%
}

\preauthor{\color{GammaDarkGreen}}
\postauthor{}
\predate{\begin{flushleft}\large\color{GammaRed}}
\postdate{\par\end{flushleft}}

\usepackage{lettrine}
\usepackage{xstring}
\newcommand{\initial}[1]{\lettrine[lines=2,findent=4pt,nindent=0pt]{\color{GammaRed}\emph{#1}}{}}
\newcommand{\lettrineabstract}[1]{\StrLeft{#1}{1}[\firstletter]\initial{\firstletter}\emph{{\StrGobbleLeft{#1}{1}}}}

\usepackage[backend=bibtex,style=numeric-comp,sorting=none,giveninits=true,citestyle=numeric]{biblatex}
\usepackage[autostyle=true]{csquotes}

\usepackage{lipsum}  

\title{
LAC-TEL: A two-layer Water Cherenkov Detector Array (WCDA) for detecting cosmic ray electrons and $\gamma-$rays}

\author{
	\authorstyle{R.~Scaria{\textsuperscript{1}} and A. Neronov\textcolor{GammaDarkGreen}{\textsuperscript{1}} \onbehalf{for the LAC-TEL Group}}
	\newline\newline
    {\footnotesize
        \textsuperscript{\color{GammaDarkGreen}1}\institution{Laboratory of Astrophysics, Ecole Polytechnique Federale de Lausanne, CH-1015 Lausanne, Switzerland}
    }\\
}

\date{\today}
\newcommand{\website}{\href{https://plan.events.mpg.de/event/543/}{Proceedings of the 9th Heidelberg Gamma-Ray Symposium}} 

\begin{document}
\sansmath\maketitle
\thispagestyle{fancy}

\lettrineabstract{The Lake telescope (LAC-TEL) project proposes the development of a Water Cherenkov Detector Array (WCDA) for the detection of high energy cosmic electron and gamma-ray induced Extensive Air Showers (EAS). A significant challenge in the characterization of such showers is the suppression of the hadronic background which is several orders of magnitude higher than the desired flux of electrons and gamma-rays. LAC-TEL aims to effectively suppress this hadronic background to the level of electron EAS above 10 TeV by using a two-layer detector configuration, allowing muon tagging to identify hadronic showers. This document introduces the LAC-TEL detectors and presents simulation results pertaining to hadronic EAS identification and suppression for a large two-layer detector array.
}

\section{Introduction}
Ground based experiments detect high energy cosmic ray (CR) electrons and gamma rays indirectly by observing their corresponding EAS signals. But these EAS events are buried within a large cosmic ray hadronic background. The CR electron flux is approximately $10^{-3}$ times the CR proton flux at 1 TeV which further falls to $\sim 10^{-5}$ at 10 TeV. Measurements from the HESS experiment on the diffuse cosmic ray electron spectrum upto 40 TeV~\cite{hess} and upper limits from LHAASO~\cite{lhaaso} for even higher energies highlights the need for strong suppression of hadronic EAS above 10 TeV for reliable measurements on the CR electron sector. Such measurements can probe nearby high energy sources and also to constrain models of particle propagation in the local environment surrounding the solar system~\cite{Neronov:2021cvw}.

LAC-TEL is designed as a two-layer WCDA where the bottom layer enables ``muon tagging" of EAS showers. The upper layer acts as a conventional electromagnetic detector while the deep going muons and very high energy particles are sampled by the lower layer. In combination, both layers provide information to identify hadron initiated showers which produces large number of muons by decay from pions and kaons compared to electromagnetic showers. This provides higher sensitivity for electomagnetic showers while the modular design of detectors enables easy scalability for larger arrays~\cite{lactelicrc}.

\section{Detector Design}
\begin{figure}
    \centering
    \includegraphics[width=1.0\linewidth]{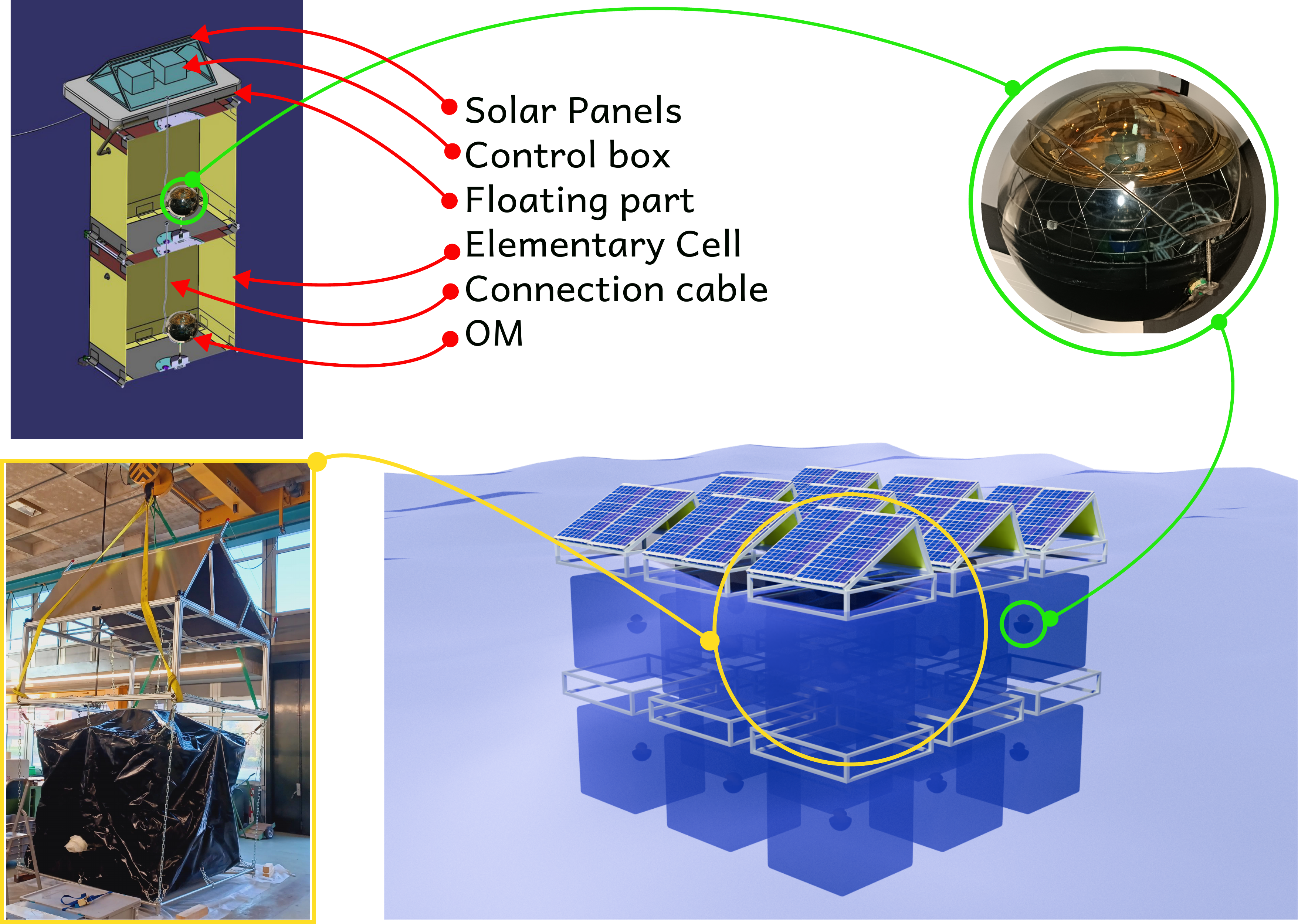}
    \caption{(Top left) A schematic of the elementary cell with the ANTARES optical modules (top right). The prototype of an elementary cell under construction (bottom left). The bottom right image shows the complete schematic of a proposed $3\times3$ mini-array for deployment and testing.}
    \label{fig1}
\end{figure}

LAC-TEL is designed as an array of multiple Elementary Cells (ECs), where each cell is made up of two light-tight water tanks each housing an optical module (OM). The OMs in turn consist of a photomultiplier tube and associated electronics. Each EC is designed around a corresponding mechanical support structure to maintain the detector shape. Additionally, a floating platform hosts the DAQ electronics box which are kept below the solar panels that powers the whole EC setup. Each tank is designed to be $3.5\times3.5\times2.5$ m$^3$ in dimensions with the OMs held approximately 50 cm above the bottom surface of each tank. The OMs from ANTARES neutrino experiment~\cite{antares} are tested, re-qualified and reused to reduce hardware costs~\cite{lactelisvhecri}.

The electronics box houses a custom made LAC-TEL board, which is controlled by a Raspberry Pi which produces the required voltages to operate the OM and monitor the signals. The signal is digitized using a Wave Catcher module. The signals are transmitted via Wi-Fi and event building is done on the central computing server based on the chosen coincidence criteria. Accurate timing information between Wave Catchers using TiCkS boards developed for the Cherenkov Telescope Array (CTA)~\cite{ticks} which provided nanosecond precision. Detailed information on detector electronics and architecture can be found on Refs.~\cite{lactelicrc,lactelisvhecri}.

\section{EAS simulations}
EAS simulations are done on a grid of 4 meters with tanks of size $3.5\times3.5\times2.5$ m$^3$ which are spread over an area of $300\times 260$ m$^2$ at an altitude of 4400 meters above sea level. This is done to have a reliable comparison with tanks in a large and continuous water body like at LHAASO-WCDA and also to understand the improvement in case of a double layer structure to a conventional WCDA. Multiple other detectors operate or are proposed at a similar altitude like HAWC and SWGO. 

\subsection{CORSIKA Simulations}
Proton and gamma ($\gamma$) ray initiated EAS showers are simulated using CORSIKA software~\cite{Heck:1998vt} (version 7.8010). CORSIKA output is then used to get response from the detector simulation framework for LAC-TEL WCDA array. Showers are generated with QGSJET-III~\cite{Ostapchenko:2024jsg,Ostapchenko:2024myl} and FLUKA~\cite{Ferrari:2005zk} as the high and low energy models, respectively. Showers are generated in the range from 1 TeV to 40 TeV in logarithmic bins of width 0.2. $\gamma-$ray showers are assumed to be identical with electron showers. 200,000 shower are generated for each type with incidence angle up to 45 degrees and each shower is reused 10 times over the array area to increase statistics. Additionally, only showers whose cores fall at least 10 meters within the outer edges of the array are chosen for further analysis.

\begin{figure}
    \centering
    \includegraphics[width=1.0\linewidth]{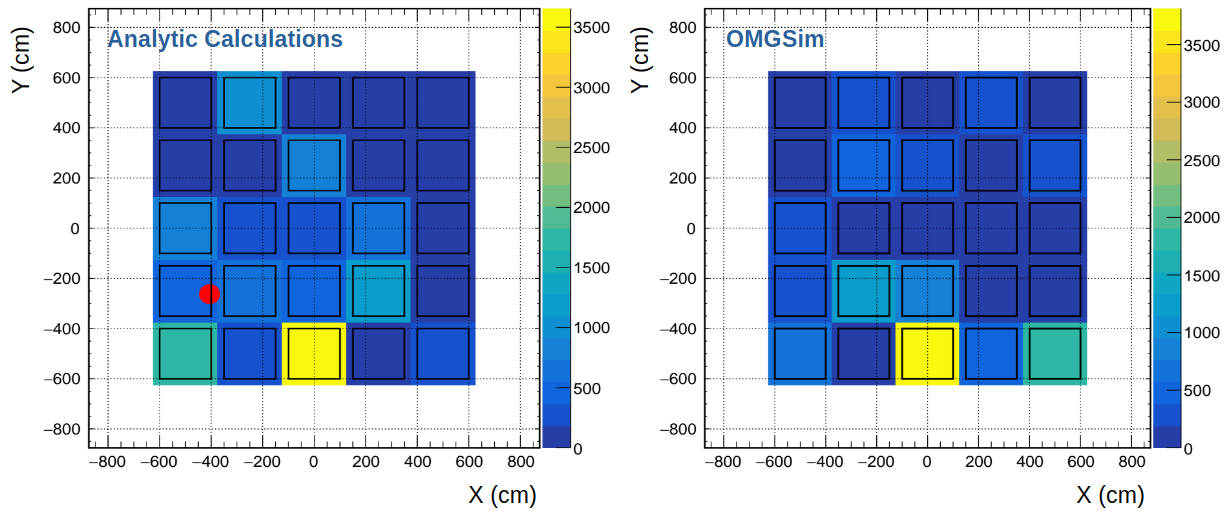}
    \caption{Comparison between analytical and OMGSim calculations of the Cherenkov photons reaching the photocathode of ANTARES OMs in a simulated EAS event. Tanks were considered to be $2\times2\times2$ m$^3$ to be consistent with single EC tests done in Lac Leman~\cite{lactelisvhecri}. The red filled circle corresponds to true simulated shower core.}
    \label{fig2}
\end{figure}

\subsection{Detector and array response}
As we reuse ANTARES OMs, a GEANT-4 based simulation framework known as OMGSim~\cite{omgsim} developed for ANTARES is suitably modified to obtain the response of LAC-TEL detectors. The reliability of simulations are tested by comparing the simulation signals with responses from a single EC prototype test. The EC tanks ($2\times2\times2$ m$^3$ dimensions) along with DAQ electronics were deployed in Lac Leman. Details of simulations for background muon signals in a single tank and in coincidence mode for two stacked tanks were performed and compared with deployment results~\cite{lactelisvhecri}. 

In a second study, the response of an EAS signal on an array of ECs have been studied based on OMGSim and on an analytical calculation which is much quicker and less computationally intensive. Since the OMGSim framework tracks and produces Cherenkov light from all particles in water, it is not feasible to perform simulations for a large number of showers. Meanwhile the analytical method is based on energy loss tables~\cite{ParticleDataGroup:2026mpi}, geometrical tracking of particles in water and the geometrical projection of the produced Cherenkov cone on the OMs. This method is much faster and can be scaled for large number of showers in a short time. Thus a limited number of showers are tested in both methods to obtain the number of Cherenkov photons that results in a signal the OMs. It is seen that the analytical method considerably reproduces OMGSim results as can be seen in Fig.~\ref{fig2}. Further results on hadron suppression shown below are based on the analytical calculation method but with larger tanks ($3.5\times3.5\times2.5$ m$^3$).

\section{$\gamma$-hadron discrimination using two-layered WCDA}
\begin{figure*}
    \centering
    \includegraphics[width=0.82\linewidth]{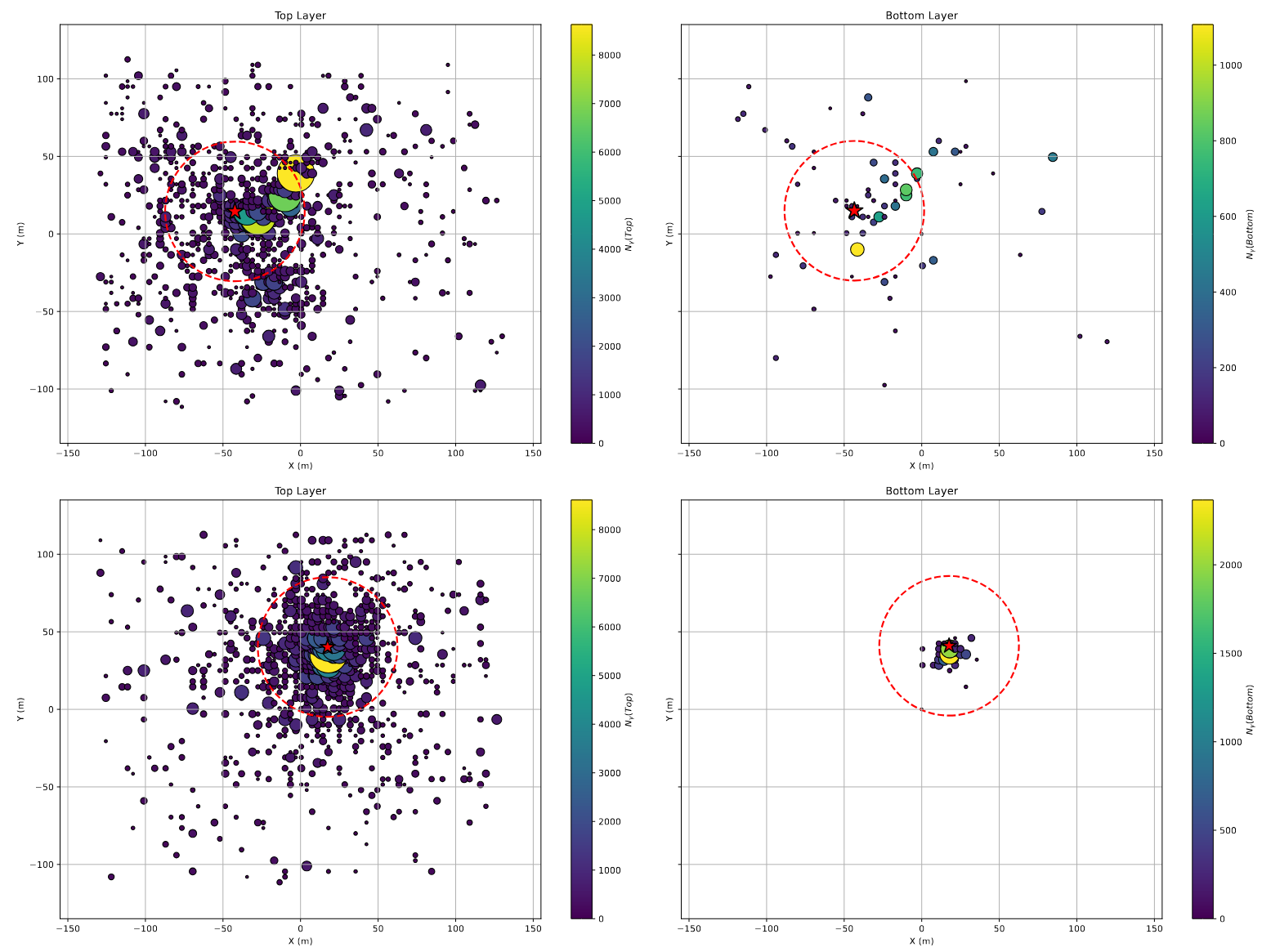}
    \caption{Response of a proton (Top panels) and a gamma (bottom panels)  event of similar number of tanks hit in the top layer ($\sim 750$) and energies. The core location is given by the red star in both top (left panels) and bottom (right panels) layers. Proton event sees a more spread out distribution in the bottom layer (70 tanks hit) while gamma event is clustered near the core (30 tanks hit). The red dashed circle corresponds to a radius of 45 m from the core.}
    \label{fig3}
\end{figure*}

 Conventional WCDAs like HAWC~\cite{HAWC:2022hny} and LHAASO-WCDA~\cite{Aharonian_2021} use shower morphology to distinguish between hadronic and electromagnetic showers. Electromagnetic showers are more compact and contained while hadronic showers are more spread out and have deep going particles away from shower core as shown in Fig.~\ref{fig3}. We use a multivariate analysis using the XGBoost algorithm within a simulated energy bin to obtain the desired classification levels. We choose the level at a minimum of 30 percent of gamma events retained after testing. Additionally, to choose nearly vertical events only showers with incident angle less than 30 degrees are chosen. 

\subsection{EAS primary sensitive variables}
Multiple EAS morphology sensitive variables are constructed and used with the general shower features like signal strength and number of tanks triggered on top and bottom layer in the multivariate model. These variables are constructed with signals from tanks away from the core region of the shower (minimum radius $R_c = 45$ m). These variables are calculated for both the top and bottom layers and are described below:
\begin{itemize}
    \item Compactness ($C$): Compactness is a variable designed to quantify the lateral two dimensional shape of the shower. It takes into consideration that signals observed by individual tanks in electromagnetic showers are smoothly decreasing from the core while hadronic showers have strong signals due to sub-showers away from core. It is quantified as $C = N_{tot}/(0.1\times sig_{R_c}^{max})$, where $N_{tot}$ is total number of tanks hit in a layer and $sig_{R_c}^{max}$ is maximum signal in a tank beyond radius $R_c$ from core~\cite{Aharonian_2021,Wu:2019yp,Zha:2017vcs}. EM showers are characteristically more compact (larger $C$) compared to hadronic EAS as can be seen in Fig.~\ref{fig3}.
    \item Average signal strength ($P$): Another variable sensitive to the lateral spread is the average signal strength away from the core, which is defined as $P = \sum_i sig_{R_c}^i/N_{R_c}$\cite{Zha:2017vcs, Wu:2019yp}. $sig_{R_c}^i$ are signals in individual tanks beyond distance $R_c$ and $N_{R_c}$ is total number of such tanks. Due to considerable signal away from core in hadronic events, $P$ tends to be larger for such events compared to $\gamma-$like events.
    \item Muon Number ($M$): Tanks above a certain threshold signal away from core can be used as an indicator for the number of muons in an event~\cite{Wu:2019yp}. We have set a minimum charge limit corresponding to 100 Cherenkov photons and the number of tanks are counted which passes this limit beyond $R_c$. This parameter is more stronger in the bottom layer as a considerable number of tanks in top layer satisfy this criteria due to EM component of shower while this part is suppressed in the bottom layer signal. As expected larger $M$ is observed for hadronic showers, especially in bottom layer.
    \item Weighted distance ($D$): OMs with larger signals can be obtained farther from the core gue to the transverse spread of sub-showers in hadronic EAS. This patchy nature is quantified by a variable which considers both signal strength and distance from the core, defined as $log_{10}D = log_{10}(\sum_i(d^i - R_c)sig_{R_c}^i/\sum_isig_{R_c}^i)$. 
    \item Signal fraction ($S$): The to layer setup allows us to use additional features like signal fraction away from core region as a discriminating variable. This again quantifies the lateral spread of the sub-showers in hadronic EAS thus having larger fraction of signal observed by a layer away from the core. It is defined as $S = \sum_isig_{R_c}^i/sig_{tot}$, where $sig_{tot}$ is the total signal obtained by summing over all tanks in a layer. EM events have $S\rightarrow 0$, as most of the signal is concentrated around the shower core.
\end{itemize}

In addition to these variables, the difference in charge seen by top and bottom layers and the ratio of triggered tanks ($N_{bottom}/N_{top}$) in a layer are also seen to be sensitive to the primary particle. All of these variables are combined together in the multivariate analysis to give a score between 0 ($\gamma-$like) and 1 (proton-like) for each event. 

\subsection{$\gamma$ - hadron separation}
\begin{figure}
    \centering
    \includegraphics[width=1.0\linewidth]{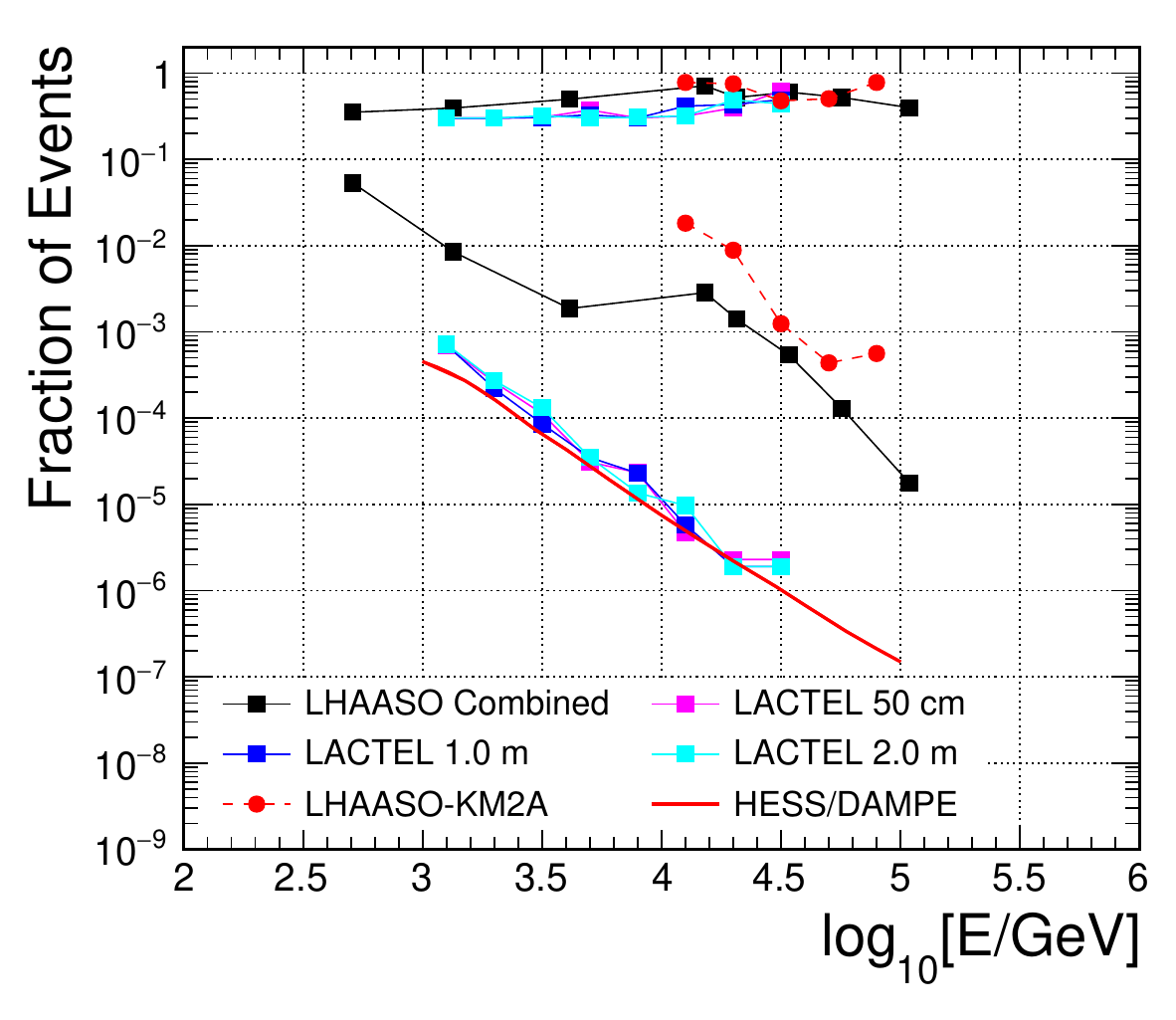}
    \caption{Fraction of surviving events among the simulated test dataset of both protons and $\gamma-$rays. The proton events are suppressed to nearly the electron spectrum level measured by HESS~\cite{hess} scaled with proton spectrum from DAMPE~\cite{DAMPE:2019gys}. The higher energy bins are limited by statistics of events in test dataset that qualify selection criteria described in text.}
    \label{fig4}
\end{figure}

The results from the multivariate analysis is shown in Fig.\ref{fig4}. Detection efficiency of $\gamma-$like events is chosen to be 30\% as taken at LHAASO~\cite{Wu:2019yp} while maximizing hadron suppression for reliable comparison. We have chosen different depths for the bottom layer from the top layer - 50 cm, 1 m and 2 m. But a significant difference in hadron suppression cannot be observed with a change in lower layer depth. It is observed that the proton rejection efficiency $p_{eff}\le 10^{-3}$ is achieved at 1 TeV which further improves to $p_{eff}\le 10^{-4}$ at 3 TeV and $p_{eff}\le 10^{-5}$ at 10 TeV. Thus the hadronic residual background at these energies are comparable to the scaled cosmic ray electron flux denoted by the solid red line for the events that satisfy the selection criteria. The last two energy bins are already at the lower limit due to limited statistics that pass the event selection. The LHAASO combined result shown by the black lines combine information from both WCDA and KM2A detectors. The suppression at lower energies is dictated by WCDA while the suppression at higher energies are KM2A dominant. Individual KM2A values are also shown~\cite{Aharonian:2020iou}.

\begin{figure}
    \centering
    \includegraphics[width=1.0\linewidth]{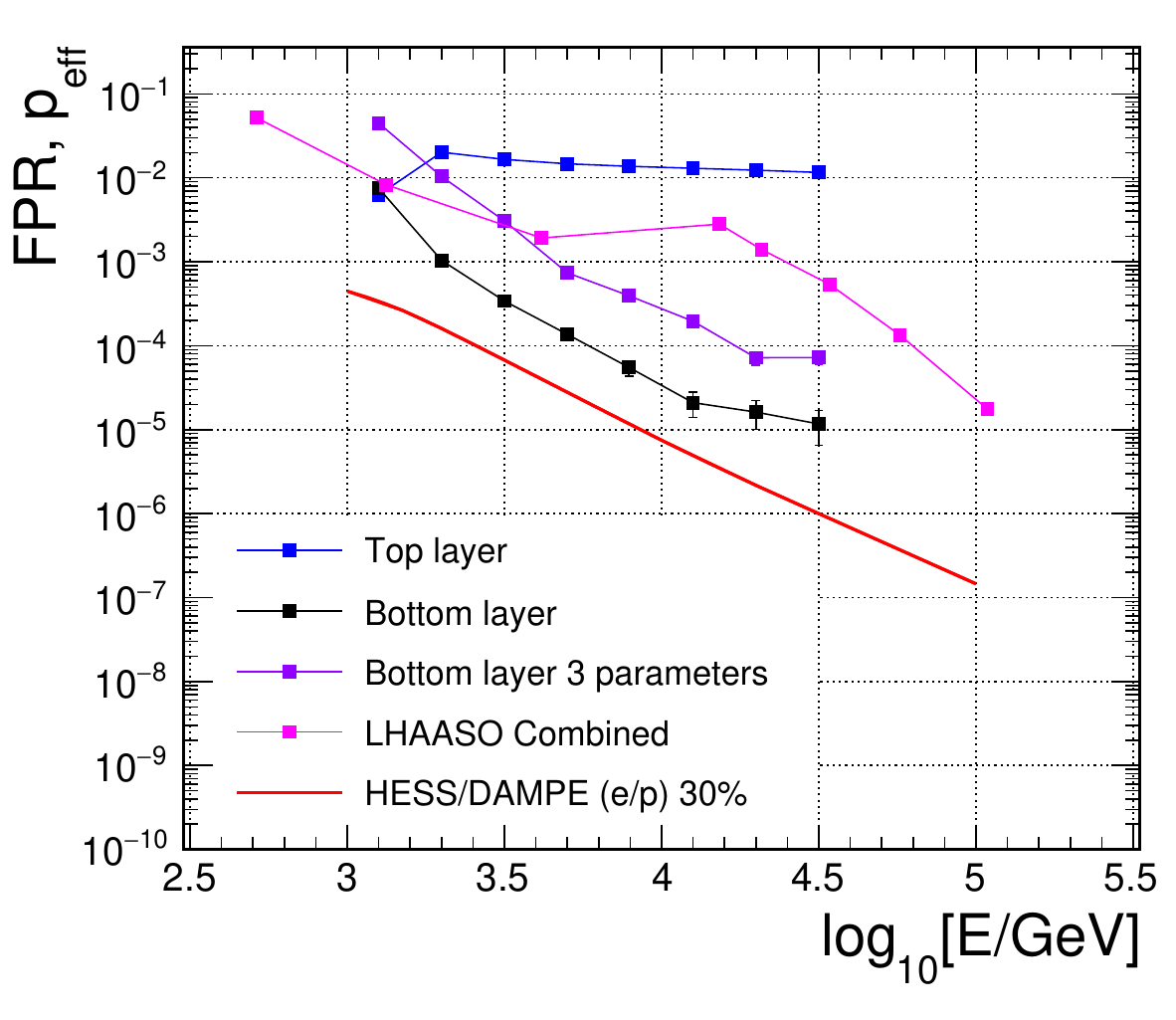}
    \caption{Hadronic background suppression as a function of energy by considering LAC-TEL top layer and bottom layer individually (conventional WCDA). The LHAASO curve uses WCDA and KM2A data in a combined analysis~\cite{Wu:2019yp}. The scaled sensitivity (HESS/DAMPE) required for detection of CR electrons is also shown at 30\% detection efficiency.}
    \label{fig5}
\end{figure}

The presence of two independent layers of tanks also allows us the ability to test our detetctor configuration against a conventional WCDA like LHAASO. In LHAASO-WCDA, the PMTs overlook a water column of approximately $5\times5\times4$ m$^3$~\cite{Aharonian_2021}. But the two layers of LAC-TEL can be considered as two different WCDAs, one more deeper than the other. A comparison of the proton rejection efficiency of the two layers are independently shown in Fig.~\ref{fig5}. As expected the top layer which sees more of the electromagnetic part of the shower (PMT depth $\sim 1.5$ m) has lesser discriminating power than the bottom layer when all the parameters which are available to a layer and was described earlier are used. The bottom layer whose PMT is approximately at a depth of 4.5 m under water is expected to see lesser contribution from electromagnetic part of EAS. The tanks being light tight only deep going electrons or $\gamma$s can trigger these PMTs, and these particles are generally near the shower core. Thus the primary sensitive parameters described earlier help provide a much stronger hadron suppression as seen by the black curve in Fig.~\ref{fig5} compared to LHAASO. This is also evident by choosing only the three parameters chosen ($C$, $P$, and $M$) for obtaining LHAASO values in Ref.~\cite{Wu:2019yp} for our calculation for the bottom layer. In that case, the results are shown by the violet curve in Fig.\ref{fig5}. The hadron rejection power is poorer at lower energies and better at higher energies. Again as can be seen by the HESS/DAMPE scaled line, the background rejection power is still not sufficient to reach CR electron level using a single layer WCDA and a double layer WCDA is necessary for that as is evident from Fig.~\ref{fig4}.

\section{Conclusion}
Initial simulations for LAC-TEL, which has been designed as a modular two-layer WCDA, indicate that the addition of a second deeper WCDA layer below the conventional WCDA layer significantly increases the ability of identifying and discriminating between electromagnetic and hadronic EAS. This also allows the top layer to have a much more shallow light detection level that can be advantageous for reconstruction of EAS properties. The improved hadron identification power can be helpful in studies on the cosmic ray electron spectrum and on the anisotropy of CR electrons. This can be helpful in identifying nearby sources and also in modeling the transport of particles in the local inter-stellar electromagnetic fields. Due to the ability of strong background rejection, LAC-TEL can also work as an ultimate $\gamma-$ray detector at the proposed energies allowing long term exposure studies over a large right ascension - declination band.

Results from prototype testing of hardware done at Lac Leman~\cite{lactelicrc,lactelisvhecri} indicate that the signal strengths produced by individual muons are well reproduced in simulations. With positive results from both sectors, further steps involve the refining of the techniques developed and to extend the prototype to the mini-array stage. Meanwhile stronger event selection and reconstruction procedures can further help in improving the hadron rejection power of a full array. These results encourages further development of the LAC-TEL concept.

\printbibliography[title={References}]





\end{document}